\documentclass[aps,prx,10pt,twocolumn,nofootinbib,notitlepage,longbibliography,floatfix]{revtex4-2}
\usepackage{amsmath,amssymb,graphicx,booktabs,xcolor}
\usepackage{natbib}
\definecolor{sea}{HTML}{133C87}
\definecolor{slate}{HTML}{546778}
\usepackage[colorlinks=true,linkcolor=sea,citecolor=sea,urlcolor=sea]{hyperref}
\newcommand{\ket}[1]{\lvert #1\rangle}

\newcommand{\HPS}{\mathrm{HPS}}
\newcommand{\Std}{\mathrm{std}}
\newcommand{\LER}{\mathcal{L}}
\newcommand{\CZ}{\mathrm{CZ}}
\DeclareRobustCommand{\suppref}[2]{\href{https://zenodo.org/records/25443497/files/Supplementary_Material.pdf\#page=#1}{#2}}
\begin{document}
\raggedbottom

\title{Hierarchical post-selection of resource states for the RHG lattice}

\author{David Dentelski}
\email{daviddentelski@gmail.com}

\date{\today}

\begin{abstract}
We introduce hierarchical post-selection (HPS)
for measurement-based quantum computation on the
Raussendorf--Harrington--Goyal (RHG) lattice.
By selectively replacing independently prepared
resource states based solely on syndrome counts,
we demonstrate that HPS at code distance $d$ can
outperform a standard implementation at distance
$d+2$, while requiring fewer simultaneously live
qubits and remaining within the same preparation
budget. Under a uniform circuit-level depolarizing
noise model with physical error rates of
$0.3$--$0.5\%$, we achieve a median logical error
rate reduction of $44.8\%$ and a median reduction
of $20.8\%$ in the peak number of live qubits for the memory experiments.
We extend our approach to logical Clifford gates,
magic-state injection and teleportation, and
five-qubit random Clifford circuits, achieving
a lower mean logical error rate than the larger
code in all configurations investigated.
Finally, we demonstrate that exploiting prior
knowledge of the desired logical observable can
provide further error suppression at no additional
preparation cost.
\end{abstract}
\maketitle

\section{Introduction}

Quantum error correction uses syndrome measurements to identify and correct errors that occur during the computation. In addition, the measured syndrome provides information about the likelihood that the correction itself will succeed. Post-selection methods exploit this information by discarding states with a high probability of logical failure. This decision can be based on various confidence measures, including the logical gap and related decoder-based metrics \cite{bombin2024fault, meister2024efficient, smith2024mitigating, chen2026scalable, akiyama2026benchmarking},
the number and spatial distribution of syndrome
events \cite{english2025thresholds, lee2026efficient},
and learned confidence measures \cite{bausch2024learning,
haug2026machine, dentelski2026soft, carty2026graph}.

Post-selection has been widely used for implementing non-Clifford gates, particularly through injection \cite{li2015magic, gidney2023cleaner, ye2023logical}, distillation \cite{bravyi2005universal, bravyi2012magic, litinski2019magic} and cultivation \cite{gidney2024magic, rosenfeld2026magic, vaknin2026high}. More recently, it has been extended to
mid-circuit protocols, where partial syndrome information
is used to discard unreliable runs or resource
states \cite{bhambay2026adaptive, staples2026scalable, mehta2026practical, chen2026online}. 

Measurement-based quantum computation (MBQC) provides a
particularly natural setting for post-selection \cite{fujii2010cluster, fujii2010topological}. There, computation proceeds through a sequence of single-qubit
measurements on an entangled resource, known as the cluster state \cite{raussendorf2001one}. In fault-tolerant
implementations, the outcomes of these measurements also
provide the syndrome information required for error
correction \cite{raussendorf2006fault}. This information can therefore
be used for post-selection without introducing additional
measurements or ancillary qubits dedicated to verification.

In this work, we propose a hierarchical post-selection (HPS) scheme on the Raussendorf-Harrington-Goyal (RHG) lattice, which is the MBQC realization of the surface code \cite{raussendorf2007fault,
raussendorf2007topological}. In the bulk, the cluster state is constructed from \textit{identical}, independently prepared 48-qubit resource states. Each resource state
can be partially measured and tested before being
connected to its neighbors through additional CZ gates. Joining accepted resources makes additional syndrome information available, allowing post-selection
to be applied recursively at successive stages of the
assembly. 

Our central objective is to determine whether post-selection
at distance $d$ can outperform conventional error correction
at distance $d + 2$ within the same qubit count. We require that both the expected total number of qubit
preparations, including retries, and the maximum number of simultaneously live qubits do not exceed those of the
larger code. Under these constraints and a uniform circuit-level depolarizing noise model, we demonstrate that HPS can achieve a lower logical error rate
(LER) while simultaneously reducing the peak number of live qubits. This is particularly attractive for photonic and
neutral-atom architectures, where physical qubits
can be continuously prepared, measured and
replaced \cite{bombin2021interleaving, bluvstein2026fault,
 arwas2026blueprint}. In such architectures, additional
preparation cycles may be considerably less costly
than increasing the spatial footprint of the device.
Although computational constraints limit our numerical
comparisons, the proposed
scheme can be extended to larger distance differences,
potentially allowing for more aggressive post-selection
on near-term hardware with limited spatial resources.

While post-selection can improve the performance of
quantum memories, its practical utility depends on
whether this advantage persists when resource states
with open boundaries are incorporated into a computation.
We therefore extend our scheme to a complete generating
set of logical Clifford gates ($H$, $S$, and CNOT),
magic-state injection and teleportation, and five-qubit
random Clifford circuits of varying depths. We also
introduce an observable-aware post-selection scheme
that exploits prior knowledge of the desired logical
observables to further suppress logical errors within
the same qubit budget.

A related hierarchical approach, Macromux, was recently proposed in \cite{birchall2026macromux} in the context of
fusion-based quantum computation \cite{bartolucci2023fusion}. Macromux prepares $M$ copies of each region, ranks them
according to their estimated quality, and fuses copies
of equal rank. For this ranking, the authors consider a score
based on the number of syndrome events and
erasures. They also introduce the frozen gap,
an extension of the logical gap to incomplete
syndrome information. The frozen gap
accounts for open boundaries by removing syndrome events
matched to these boundaries and penalizing the resulting
logical gap accordingly. Along similar lines, Staples \textit{et al.}
\cite{staples2026scalable} introduced the partial gap,
which estimates the logical gap by accounting for the
possible outcomes of the syndrome checks that have yet to be measured. Both approaches, however, require additional classical
processing to evaluate their confidence scores. The
frozen gap requires multiple matching calculations,
while the partial gap additionally involves a search
over possible completions of the syndrome. Although
these scores can be precomputed for sufficiently small
regions, the number of possible syndrome configurations
grows exponentially with the number of available checks,
limiting the scalability of this approach.

In contrast, HPS uses the number of syndrome
events to determine whether a region should be
accepted or prepared again. This eliminates the
need to prepare multiple copies in advance and
requires neither additional decoding nor
precomputed confidence scores for post-selection. We adapt both gap-based
approaches to resource states with open boundaries
and compare them with our syndrome-counting scheme.
We find that the ability to reject and replace smaller
regions during assembly has a substantially greater
impact on the LER than the sophistication of the
post-selection criterion itself.

\begin{figure*}[t]
\includegraphics[width=\textwidth]{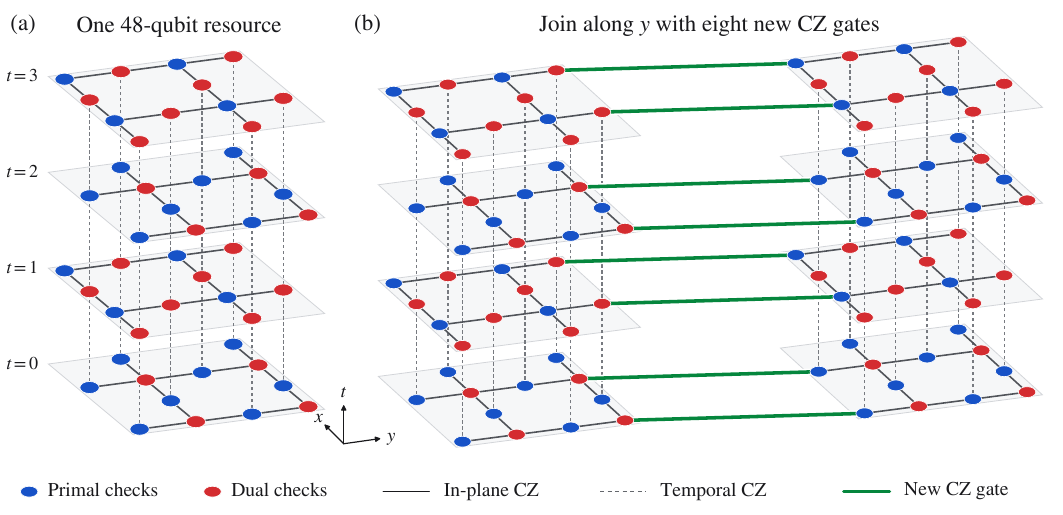}
\caption{\label{fig:resource} Elementary resource state and spatial join.
(a) A 48-qubit resource state spanning four consecutive
layers of the RHG lattice. Blue and red dots denote
physical qubits whose measurement outcomes contribute
to primal and dual parity checks, respectively.
Solid and dashed lines represent intra-layer and
inter-layer CZ gates, respectively.
(b) Two neighboring resource states are joined along
the $y$ direction through eight additional CZ gates
(green). Both panels show the full preparation graph,
including qubits that can be measured before the join.}
\end{figure*}

\section{Cluster-state construction}
\subsection{Geometry and resource count}
We consider a quantum memory of odd code distance $d$
consisting of $T$ consecutive layers of the RHG lattice,
alternating between primal and dual layers. Each layer
contains $d^{2} + (d - 1)^{2}$ data qubits and $d (d - 1)$
syndrome-like qubits, following the construction
in Ref.~\cite{arwas2026blueprint}. Preparing the full
cluster state therefore requires
\begin{equation}
 Q(d,T)=T[3d(d-1)+1]
 \label{eq:cost}
\end{equation}
physical qubit preparations. We model the memory as a noisy segment embedded within a continuing computation, with ideal input and output layers at its temporal boundaries. These additional layers are excluded from
both $T$ and the qubit count for both the post-selected
and standard memories (Appendix~\ref{app:rhg}).

\subsection{Assembly of a four-layer tile}
\begin{figure*}[t]
\includegraphics[width=\textwidth]{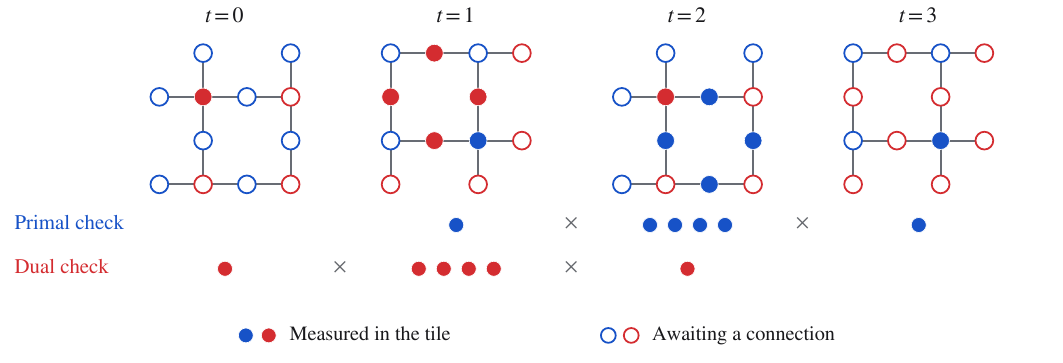}
\caption{\label{fig:checks}The two checks available inside a single tile. Each layer is viewed along the time axis. Filled circles denote qubits measured in the physical $X$ basis. Open circles still need a CZ gate outside the tile. Each lower row groups the six measured outcomes of one color by layer. Their product gives one check. The dual check spans the first three layers and the primal check spans the last three.}
\end{figure*}

Within each four-layer segment, we partition the lattice into $4\times4\times4$ tiles. Each bulk tile contains 48 qubits and 72 internal CZ gates [Fig.~\ref{fig:resource}(a)]. Every qubit is prepared in $\ket{+}$ and can be measured in the $X$ basis as soon as its last CZ gate has been applied. We retain the qubits whose remaining neighbors lie outside the tile. A check becomes available only when every outcome in its support has been measured. In an isolated bulk tile, 12 measurements determine two six-body parities, one primal and one dual (Fig.~\ref{fig:checks}). 

Joining two tiles along $y$ [Fig.~\ref{fig:resource}(b)] permits eight further measurements. Together with earlier outcomes, these complete two checks across the interface. Of the six checks available on the pair, four could already have triggered a retry on a single tile. Appendix~\ref{app:policies} illustrates the next two spatial joins (Fig.~\ref{fig:assembly}). We join neighboring tiles along $y$ and then join the resulting pairs along $x$. Tiles truncated by a spatial boundary are first merged with their neighbors. To complete the segment, we make the remaining connections along $x$ and then along $y$. The last stage at which a region can be rejected need not coincide with the last spatial join.

\subsection{Temporal boundaries}
A region can be discarded and prepared again only
while it remains independent of the encoded logical
state. Once connected to the incoming memory, discarding
the region would also compromise the logical information.
Each interface between consecutive layers requires $d^{2}+(d - 1)^{2}$ CZ gates. All such gates are subject to noise, including those connecting independently prepared segments. Consider, for example, a memory consisting of six layers. Appending the last two layers to an already attached four-layer segment would prevent us from using any additional syndrome information for post-selection.
Instead, we extend each four-layer tile by two layers before connecting neighboring tiles. This allows additional syndrome checks to be completed while retaining the ability to reject and replace individual tiles.

More generally, we write $T= 4m + r$, where $0\leq r<4$, and partition the memory into segments of lengths
\begin{equation}
\bigl(4+r,\underbrace{4,\ldots,4}_{m-1}\bigr).
 \label{eq:segments}
\end{equation}
For $r>0$ each bulk tile in the first segment is
extended by $12 r$ qubits, preserving its spatial
footprint. This temporal extension precedes spatial assembly and requires $r$ to be known before the first attachment. No ideal boundaries are introduced between
successive segments.

\section{Hierarchical post-selection}

\subsection{Hierarchical assembly}

Consider the two resource states depicted in Fig.~\ref{fig:resource}(b). Before connecting them,
we can measure 12 qubits in each resource state, allowing us to evaluate two independent syndrome checks. If a syndrome event is detected, we can discard the
corresponding resource state and prepare it again at the cost of 48 additional qubit preparations. Connecting the two resource states allows us to measure
eight additional qubits and evaluate two additional
syndrome checks. However, rejecting the combined state now requires us to prepare both resource states again.
All preparation attempts, including retries, count
toward the preparation budget.

We generalize this procedure to successive stages of the cluster-state assembly, which we refer to as \emph{hierarchical post-selection} (HPS). Starting with
individual resource states, we apply post-selection
before joining them into larger regions. At each subsequent stage, we use the newly available syndrome
information to decide whether to accept or reject the combined region. Upon rejection, only the affected region is prepared again, following the same hierarchy
of post-selection tests, while all other accepted regions are retained. This approach allows us to detect and discard faults early in the assembly, when the cost of rejection is relatively low, while retaining the ability to detect
additional faults as larger regions are constructed.

\subsection{Qubit budget}

To assess the benefit of HPS,
we compare a post-selected memory of distance $d$ with a standard memory of distance $d+2$, both of
duration $T$ and subject to the same physical noise
model. We impose two constraints on the post-selected memory.

First, the expected total number of qubit preparations,
including all retries at every stage of the hierarchy,
must not exceed that of the standard memory. From
Eq.~(\ref{eq:cost}), the average number of additional
qubit preparations available for post-selection is
therefore bounded by $
Q(d + 2, T) - Q(d, T)=6T (2d + 1)$.
At fixed $T$, this allowance grows linearly with $d$,
whereas the number of qubits required to construct
the cluster state grows quadratically. Consequently,
the relative overhead available for post-selection decreases with increasing code distance.

Second, the maximum number of simultaneously live
qubits must not exceed that of the standard memory.
A qubit is considered live from its preparation until
its measurement or rejection. Since the physical sites
occupied by a rejected region can be reused for its
replacement, additional retries do not increase the
peak number of live qubits for a fixed assembly
schedule.

While the first constraint is imposed on average,
the second must be satisfied at every stage of the
assembly, including during retries.

\subsection{Acceptance criterion}

We adopt a simple acceptance criterion based on the
number of syndrome events within each region, assigning
equal weight to primal and dual syndrome events. Only checks for which all measurement outcomes are
available at the time of the decision are included.

Let $h$ denote the number of syndrome events detected
within a given region. We accept the region if $h<k$
and reject it if $h>k$, where $k$ is an integer
threshold. For $h=k$, we accept the region with
probability $f$. Regions with no syndrome events are
always accepted.

The introduction of the continuous parameter $f$
allows us to interpolate between consecutive integer
thresholds and thus fine-tune the expected number of
qubit preparations within the available budget.
Both $k$ and $f$ are determined prior to the computation
and may vary between stages of the hierarchy.

\subsection{Constructing the hierarchy}

Our guiding principle is to prioritize rejection at
the earliest possible stage of the assembly, where
its cost is lowest. We begin with individual resource
states and initially require that all available
syndrome checks are satisfied, corresponding to
$k = 0$ and $f = 1$. If the expected preparation cost remains within the available budget, we extend post-selection to the
next stage of the hierarchy, provided that the peak
qubit constraint is also satisfied. At this stage, only the newly available syndrome checks can contribute
to the rejection of a region, since all previously
evaluated checks have already been satisfied.

We repeat this procedure until requiring zero syndrome
events at the next stage would exceed the preparation
budget. We then adjust $k$ and $f$ at this stage to
reach the target preparation cost, keeping all previous
acceptance criteria unchanged. No further post-selection
tests are performed, although subsequent measurement
outcomes remain available for decoding.

When all active tests already require zero syndrome
events, we refer to the post-selection as
\emph{saturated}. In this regime, further utilization of the available budget requires additional syndrome checks to become accessible before attachment to the
ongoing computation. We therefore explore additional spatial joins, subject to the peak qubit constraint, until the preparation budget is exhausted or no
further checks can be accessed.

We apply the same procedure across all code distances,
memory durations, and physical error rates. To allow
for statistical fluctuations, we target $\approx 99\%$ of
the preparation budget. The recursive calculation of
the expected preparation cost, the assembly order,
and the threshold calibration are detailed in
Appendix~\ref{app:policies}.

\begin{figure*}[t]
\includegraphics[width=\textwidth]{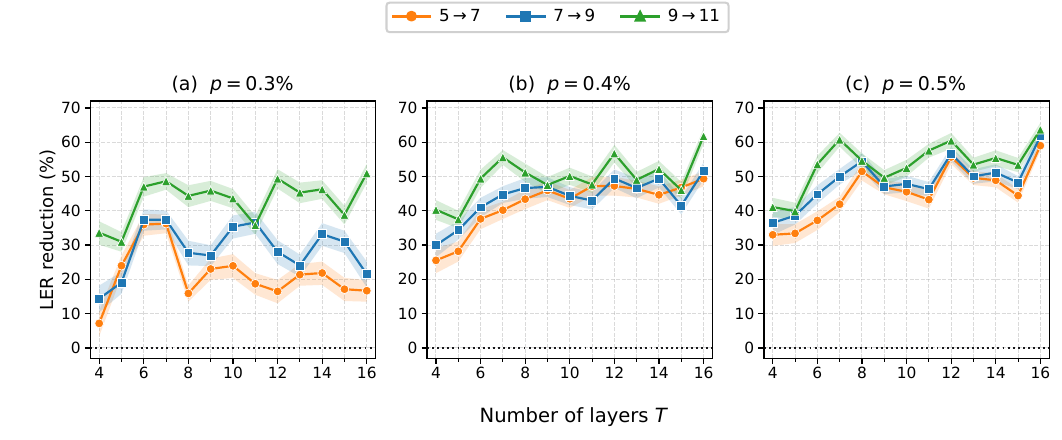}
\caption{\label{fig:depths}Relative reduction in the logical error rate (LER) as a function of the number of layers $T$ for physical
error rates of (a) $p=0.3\%$, (b) $p=0.4\%$, and
(c) $p=0.5\%$. Each curve compares a post-selected
memory of distance $d$ with a standard memory of
distance $d + 2$. The LER is averaged over the logical
observables $X_L$ and $Z_L$. The dotted horizontal
line indicates equal logical error rates, and shaded
regions represent pointwise $95\%$ confidence intervals.}
\end{figure*}

\section{Simulation and decoding}

Throughout this work, we employ a uniform circuit-level
depolarizing noise model to simulate quantum memories,
logical gates, and quantum algorithms on the RHG lattice.
We use Stim \cite{gidney2021stim} for stabilizer simulations,
Tsim \cite{tsim2026} for magic-state injection and teleportation,
and the correlated minimum-weight perfect matching
(MWPM) implementation in PyMatching v2.4.0 \cite{pymatchingv2}
for decoding. We assume ideal qubit storage, reuse,
and temporal boundaries.

We quantify the performance of our scheme through the
relative reduction in the LER,
\begin{equation}
    R=100\left(1-\frac{\LER_{\HPS}(d)}
    {\LER_{\Std}(d+2)}\right),
    \label{eq:reduction}
\end{equation}
where $\LER_{\HPS}(d)$ and $\LER_{\Std}(d + 2)$ denote
the logical error rates of the post-selected and
standard implementations, respectively, averaged over
the logical observables considered in each experiment.
Positive values of $R$ indicate an advantage of
post-selection. All reported confidence intervals are at the $95\%$ level. 
\section{Memory performance}\label{sec:memory}

We begin by investigating the performance of HPS in a memory experiment. We compare
post-selected memories of distances $d=5, 7, 9$ with
standard memories of distances $d + 2$, for memory
durations ranging from $T = 4$ to $T = 16$ layers and
physical error rates of $p=0.3\%,0.4\%$ and $0.5\%$.
For each configuration, we evaluate the logical error
rate averaged over the two logical observables $X_L$
and $Z_L$.

Fig.~\ref{fig:depths} presents the relative reduction
in the LER as a function of the memory duration for
each physical error rate and code distance. Remarkably,
HPS outperforms the larger
code in all 117 configurations, with a median LER
reduction of $44.8\%$ and individual reductions ranging
from $7.2\%$ to $63.7\%$. 

\begin{figure*}[t]
\includegraphics[width=\textwidth]{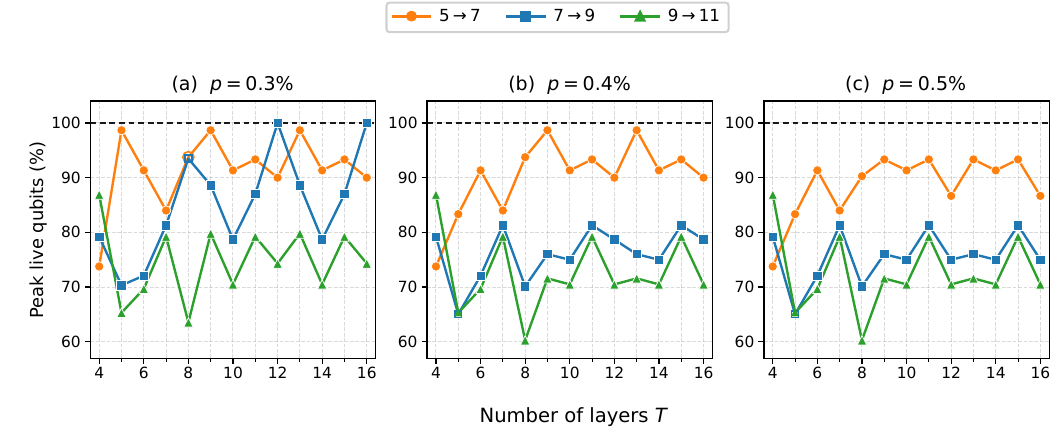}
\caption{\label{fig:usage}Peak number of live qubits for the schedules in Fig.~\ref{fig:depths}, expressed as a percentage of the peak for the unselected distance-$(d+2)$ memory. The dashed line marks equal peaks. Only two schedules reach the reference peak, both in panel (a).}
\end{figure*}

In addition to suppressing logical errors, HPS reduces the number of simultaneously
live qubits required to implement the memory. Fig.~\ref{fig:usage} shows the peak number of live
qubits as a percentage of that required by the
corresponding standard memory. We observe a reduction
in 115 out of the 117 configurations, with a median
saving of $20.8\%$. In the
remaining two configurations, the peak number of live
qubits is identical for both approaches. The absolute LER and the total number
of qubit preparations, including retries, are presented
in Appendix~\ref{app:rates}.

The median LER reduction increases with the physical error
rate, from $31.0\%$ at $p=0.3\%$ to $46.6\%$ at $0.4\%$
and $49.7\%$ at $0.5\%$ (Fig.~\ref{fig:depths}). At each
of these rates, the median reduction also increases with
code distance. At lower noise, syndrome events are less
frequent, and HPS can reach saturation before exhausting
the preparation budget. Larger patches expose more checks
before attachment, which may compensate for this effect.
We explore this possibility at $p=0.20\%$ and $0.25\%$
in Sec.~\ref{sec:lowernoise}.

The advantage of HPS can decrease when the memory grows
by a single layer. For $d=5$ and $p=0.3\%$, the LER
reduction falls from $36.3\%$ at $T=7$ to $15.9\%$ at
$T=8$. This drop coincides with a change in the assembly
schedule. We prepare the seven layers as a single segment,
whereas the eight-layer memory requires an irreversible
join between two four-layer segments. Faults introduced
at this join cannot trigger a retry.

The mean LER can also conceal a loss for an individual
observable. In all 54 configurations with an odd number
of layers, the estimated LER reduction is larger for
$Z_L$ than for $X_L$. In three of the 117 configurations,
all at $p=0.3\%$, the estimated $X_L$ error rate increases.
For example, at $d=7$ and $T=5$, HPS raises the $X_L$
error rate by $19.7\%$ and lowers the $Z_L$ error rate
by $79.4\%$. Averaging the two error rates before taking
their ratio gives a $19.1\%$ reduction in the mean LER.
The temporal boundaries and the distribution of accessible
primal and dual checks may both contribute to this
asymmetry. We return to it for the logical Hadamard gate
in Sec.~\ref{sec:gates}.

\section{Local retries and the choice of post-selection criterion}
\label{sec:gaps}

Two syndromes with the same number of events can carry
different risks of logical failure. How much can we gain
by using the locations of these events, and how much do
we gain by acting on them early? To separate these effects,
we compare syndrome counting with the frozen gap \cite{birchall2026macromux} and
an approximation to the partial gap \cite{staples2026scalable}. We adapt both
scores to the open boundaries of the RHG memory (Appendix~\ref{app:gaps}). We use fresh samples for 72 memory configurations spanning
$T=4$ to $11$ layers and the same three distances and
physical error rates as in Sec.~\ref{sec:memory}. All
policies operate at the same distance $d$, with the same
noise model, CZ gate order and final decoder. The standard
memory at $d+2$ sets the qubit budget.

\begin{figure*}[t]
\centering
\includegraphics[width=\textwidth]{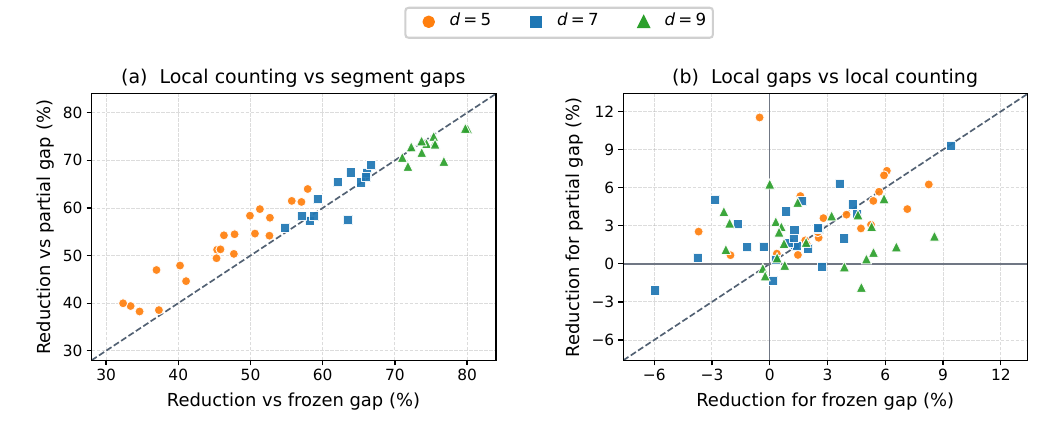}
\caption{\label{fig:gaps}Effect of the timing and criterion
for post-selection on the mean LER at fixed distance and
matched expected preparation cost. Each point represents
one memory configuration. The horizontal and vertical axes
give the reductions for comparisons involving the frozen
and partial gaps, respectively. (a) Switching from a single
gap test per segment to HPS with syndrome counting.
(b) Replacing counts with gap scores at the same stages
of HPS. Positive values favor the replacement in each
panel. Dashed lines indicate equal reductions for the two
scores. The panels use different scales.}
\end{figure*}

We first ask whether a single gap test on a completed
segment can compensate for the loss of local retries.
We match the expected preparation cost of HPS separately
for each segment. A rejection now requires preparing
the entire segment again. Holding the incoming interface
while assembling a full segment exceeds the peak qubit
limit in 27 configurations. In all 45 feasible
configurations, HPS with syndrome counting achieves a
lower mean LER than either gap test [Fig.~\ref{fig:gaps}(a)].
The median reductions are $57.9\%$ relative to the frozen
gap and $59.8\%$ relative to the partial gap. To isolate the effect of hierarchical assembly,
we also compare the two approaches using syndrome
counting in both cases. HPS achieves a lower
estimated LER in all 45 configurations, with a
median reduction of $67.1\%$ relative to
whole-segment post-selection
(\suppref{15}{Tables S17--S19}).

We next retain the hierarchy and change only the
acceptance criterion, matching the conditional acceptance
probability at each test. All three criteria give
identical decisions in four configurations. Across the
remaining 68, the median reduction in LER relative to
counting is $1.8\%$ for the frozen gap and $2.5\%$ for
the partial gap [Fig.~\ref{fig:gaps}(b)].  

These results suggest that the effectiveness of
post-selection depends more strongly on when and where
rejection is performed than on the sophistication of
the acceptance criterion. By preserving previously
accepted regions, HPS allows the available qubit budget
to be used more efficiently, enabling more stringent
post-selection at successive stages of the assembly.
The relatively modest additional improvements obtained
with gap-based criteria further suggest that simple
syndrome counting captures much of the benefit of
hierarchical post-selection, while avoiding the
computational overhead associated with decoder-based
confidence measures.

In a separate CPU benchmark, the median time spent on
HPS decisions per accepted memory, including retries,
was $0.78\,\mu\mathrm{s}$ for counting. Precomputed
lookup tables brought the online costs of the frozen
and partial gaps to $0.83\,\mu\mathrm{s}$ and
$0.79\,\mu\mathrm{s}$, respectively. Building these tables
took a median of $0.08$ seconds per configuration for
the frozen gap and $10.21$ seconds for the partial gap.
All three methods require budget calibration, but counting
requires no matching calculations for post-selection.
Appendix~\ref{app:gap-time} describes the benchmark,
and the \suppref{14}{supplementary tables}
give the full results.

\section{Logical Clifford operations}\label{sec:gates}

While HPS substantially reduces the LER of a quantum
memory, its advantage during a logical computation
is less evident. Logical gates can introduce additional
errors after the resource states have been connected
to the computation and can no longer be discarded.
Increasing the code distance provides additional
protection against these errors as well. We therefore investigate whether HPS can still
outperform the larger code when implementing a
complete generating set of logical Clifford gates,
consisting of the Hadamard ($H$), phase ($S$) and
controlled-NOT (CNOT) gates.

We follow the RHG constructions of
Ref.~\cite{arwas2026blueprint}. For $H$, we rotate the
continuation of the lattice by $90^{\circ}$. For $S$, we
fold the patch along its diagonal, apply CZ gates between
mirror partners and alternate the signs of the $Y$
measurements along the diagonal~\cite{moussa2016transversal}.
For CNOT, we apply transversal CZ gates between
corresponding data qubits of the two patches. We include
both patches in the preparation and peak qubit counts.
All additional CZ gates are subject to the same noise
as in the memory experiment. We use the same ideal temporal boundaries as in the
memory experiment, defined in the local frame of each
patch. For $H$ we decode the full memory syndrome,
whereas for $S$ and CNOT we use the syndrome checks
along the propagated observable \cite{cain2025fast}.
Although different observables may require different
readout bases, all observables for a given gate share
the same underlying faults and HPS decisions
(Appendix~\ref{app:gate-method}).

\begin{figure*}[!t]
\centering
\includegraphics[width=\textwidth]{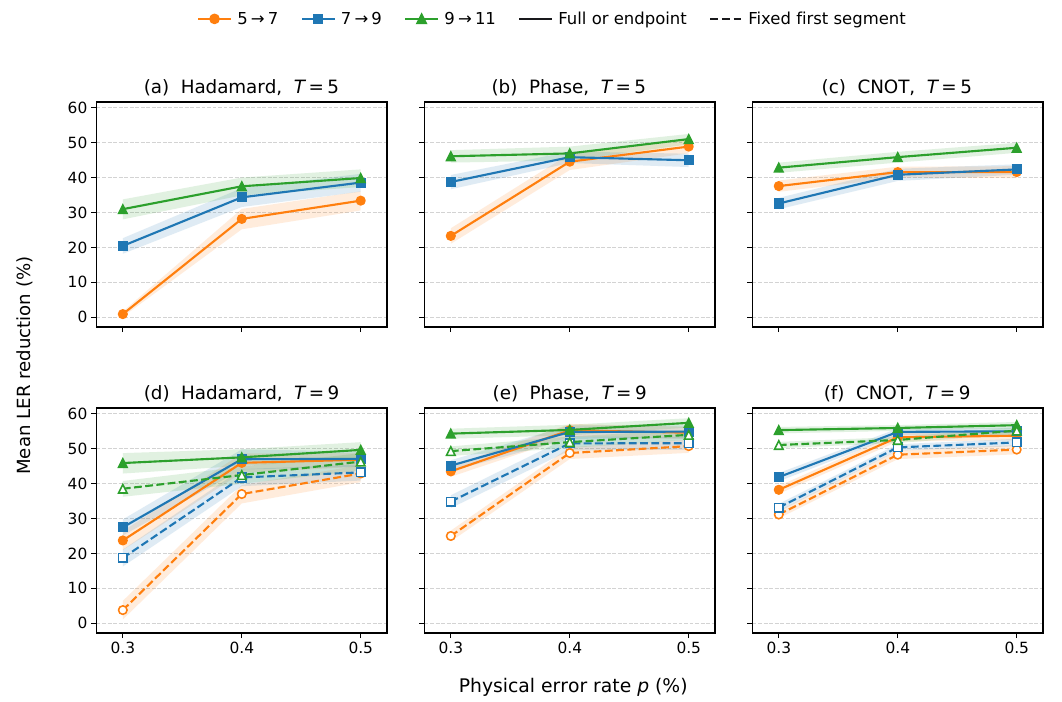}
\caption{\label{fig:gate-means}Relative reduction in the
mean LER for the logical $H$, $S$ and CNOT gates as a
function of the physical error rate $p$. We average the LER over all
tested observables for each gate before calculating
the relative reduction. (a)--(c) Readout
immediately after the gate ($T=5$). (d)--(f) Readout
after four additional layers ($T=9$), using the full
preparation budget from the outset (solid lines) or
keeping the first segment fixed (dashed lines).
Shaded regions represent pointwise $95\%$ confidence
intervals.}
\end{figure*}

\subsection{Mean logical error rates}

We apply each gate on the fifth layer and read out the
logical state either immediately ($T=5$) or after four
additional layers ($T=9$). In the latter case, we ask how much we
gain by knowing the duration of the computation before
preparing the first segment. We compare two ways of preparing the nine layers.
In the first, we construct the hierarchy using the
full preparation budget for $T=9$. In the second, we
keep the first segment fixed, using the same regions
and acceptance thresholds as for $T=5$. We prepare
the remaining four layers identically in both cases.
As in the memory experiment, no check across the join
can trigger a retry.

For each gate, we average the LER over all tested
input observables, giving each equal weight. These are
$X$ and $Z$ for $H$, $X$, $Y$ and $Z$ for $S$, and
$XI$, $IZ$, $ZI$, $IX$ and $YZ$ for CNOT, with the
control qubit listed first. For each input observable,
we count a logical error whenever the decoded sign of
the corresponding output observable is incorrect.
We then compare the mean LER at distances $d$ and
$d+2$ using Eq.~(\ref{eq:reduction}).

Fig.~\ref{fig:gate-means} presents the results for
the same three code distances and physical error rates
as in the memory experiment. HPS reduces both the mean
LER and the peak number of live qubits in all 81
configurations while satisfying the preparation budget.
The median LER reduction is $45.9\%$ across all
configurations. The median LER reduction is $40.8\%$ immediately after the gate and $53.3\%$ after four additional layers
when using the full budget. Even when we keep the
first segment fixed, the median reduction is $48.3\%$.
The \suppref{18}{supplementary tables} give
the individual failure counts and qubit requirements.

\begin{figure*}[!t]
\centering
\includegraphics[width=\textwidth]{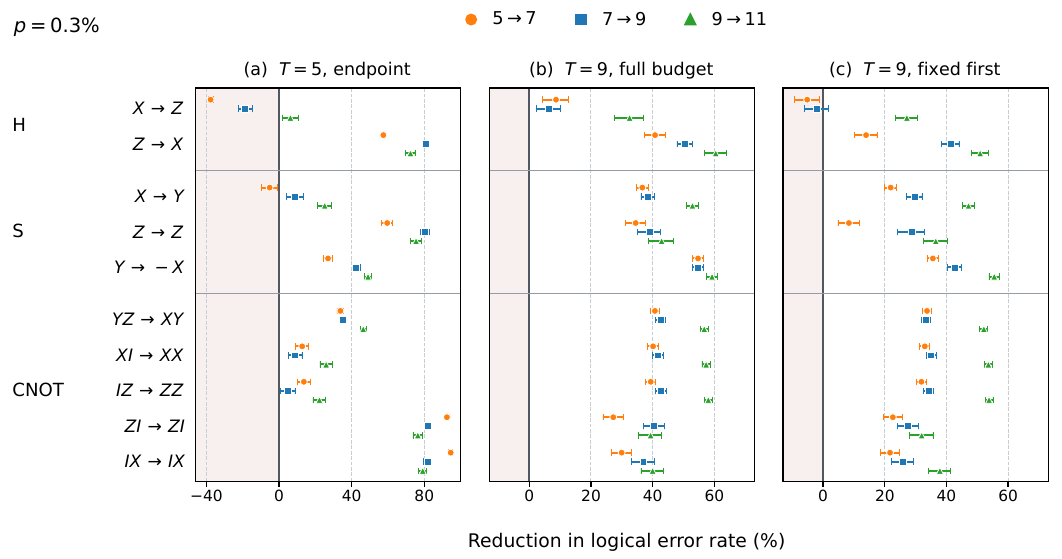}
\caption{\label{fig:gate-products}Relative LER reduction
for each logical observable at $p=0.3\%$. Each row
shows the input observable and its image under the
gate, with the control qubit listed first for CNOT.
(a) Immediate readout. (b) and (c) Readout after four
additional layers with the full budget and with the
first segment fixed, respectively. Horizontal bars
represent pointwise $95\%$ confidence intervals.
The shaded regions indicate a lower LER for the
standard implementation at distance $d+2$.}
\end{figure*}

Planning for all nine layers gives a lower estimated
mean LER in all 27 comparisons. For example, for $H$
at $d=5$ and $p=0.3\%$, fixing the first segment
reduces the improvement from $23.7\%$ to $3.8\%$.
In this case, however, the fraction of the preparation
budget used also decreases from $99.3\%$ to $80.8\%$.
Since we do not reallocate the unused budget to the
second segment, the difference reflects both the
earlier choice of the first segment and the smaller
number of preparations.

\subsection{Dependence on the logical observable}

A reduction in the mean LER can conceal an increase
for a particular logical observable. Of the 270
individual comparisons, 264 favor HPS, four favor
the larger code and two are inconclusive at the
pointwise $95\%$ confidence level. All four losses
occur at $p=0.3\%$, three for $X\to Z$ under $H$
and one for $X\to Y$ under $S$
(Fig.~\ref{fig:gate-products}). With the full nine-layer
budget, HPS reduces the LER in all 90 individual
comparisons. Figures~\ref{fig:gate-products4}
and~\ref{fig:gate-products5} show the results at
$p=0.4\%$ and $0.5\%$, respectively.

The asymmetry is particularly pronounced for $H$
at $d=5$, $T=5$ and $p=0.3\%$. HPS increases the LER
for $X\to Z$ by $37.6\%$ and decreases it for $Z\to X$
by $57.5\%$. In absolute terms, the decrease for one
observable barely compensates for the increase for
the other. The mean LER consequently falls by only
$0.92\%$. At $T=5$, the Hadamard gate amounts to a change of the
output frame. Nevertheless, the reduction is much smaller than the $24.0\%$ obtained for the corresponding memory. One possibility for this discrepancy is that their schedules impose different peak
qubit constraints. The memory schedule allows $150$
live qubits, whereas the gate schedule allows only
$136$. Under our assembly rule, this limits HPS to
$47$ checks before attachment for $H$, compared with
$60$ for the memory. Of these $47$ checks, only $15$
are primal checks associated with the input $X$
observable, while $32$ are dual checks associated with
$Z$. This imbalance may contribute to the weaker
protection of $X$.

\begin{figure*}[!t]
\centering
\includegraphics[width=\textwidth]{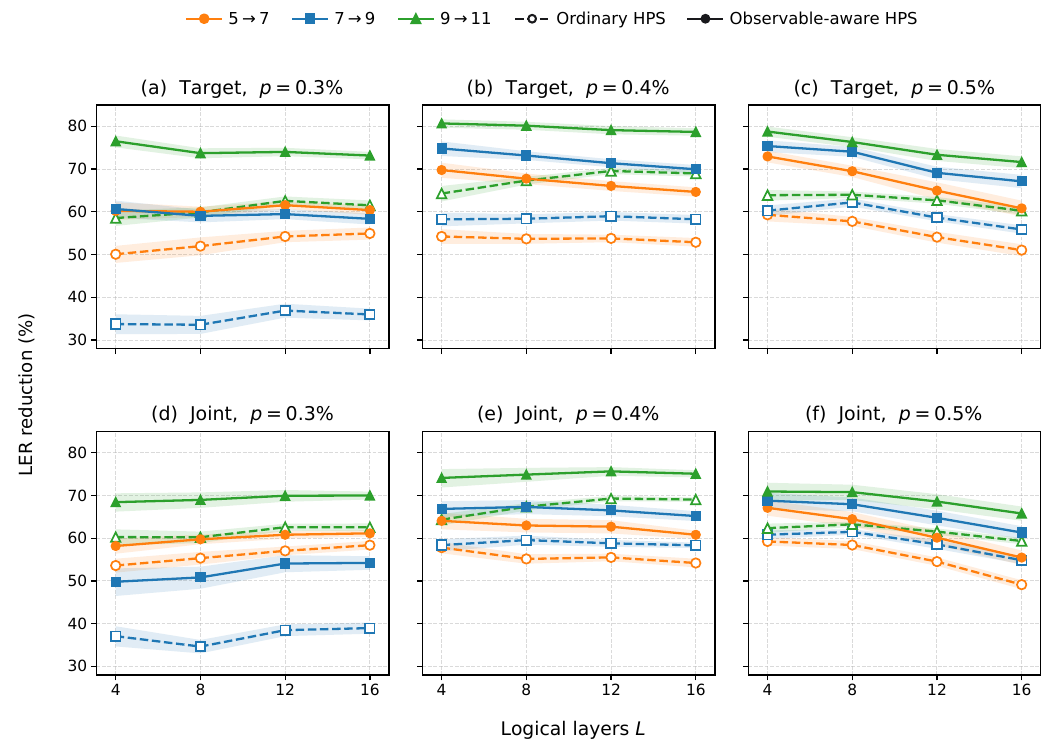}
\caption{\label{fig:random}Relative LER reduction as a function of circuit depth for five-qubit random Clifford circuits.
The upper and lower rows correspond to the target
and joint readouts, respectively. Each point is obtained by averaging the LER over 40 random circuits. Dashed and solid lines represent ordinary and
observable-aware HPS, respectively. Shaded regions
represent pointwise $95\%$ confidence intervals.}
\end{figure*}

When the logical observable is known in advance, we
can give higher priority to the checks associated
with it. In six separate tests at
$p = 0.3\%$, this reduced the LER by $3.0$--$9.7\%$ relative
to counting all events equally, using the same assembly
and expected number of preparations. The resulting LER was also
significantly lower than that of the larger code in
three of these six cases
(Appendix~\ref{app:tailored}). We next investigate how
to allocate retries when the observable evolves
through a sequence of logical gates.

\begin{figure*}[!t]
\centering
\includegraphics[width=\textwidth]{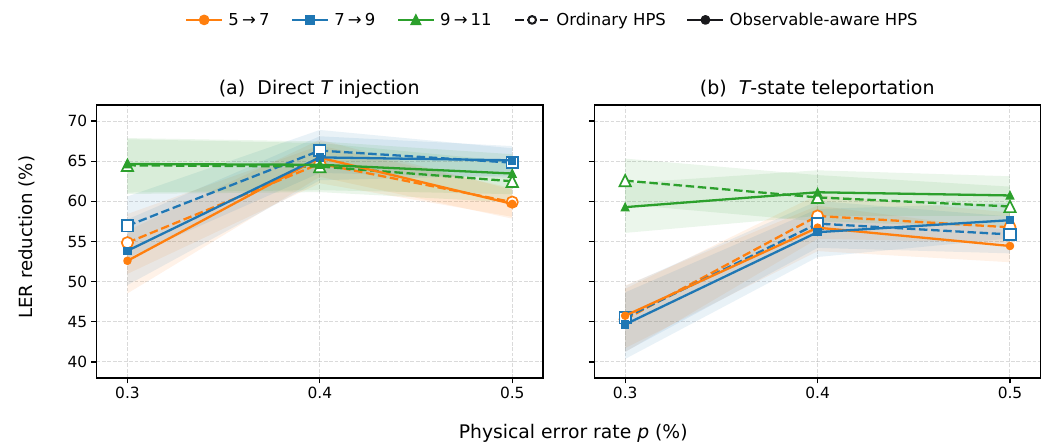}
\caption{\label{fig:magic} Relative reduction in the probability of a wrong corrected outcome for (a) direct $T$ injection and (b) teleportation of a supplied $T$ state. Each test uses two patches and nine layers. Symbols and bands follow Fig.~\ref{fig:random}. Both curves of a given color share the same unselected reference. The \protect\suppref{26}{supplementary tables} give intervals for the direct policy comparisons.}
\end{figure*}

\section{Logical circuits}\label{sec:algorithms}

\subsection{Allocating retries to an observable}
Having demonstrated the advantage of HPS for individual
logical gates, we now investigate whether it persists throughout a quantum computation involving
multiple logical qubits and successive logical gates.
In particular, errors introduced during the computation
can accumulate and propagate between logical qubits \cite{cain2024correlated},
potentially diminishing the advantage gained through
post-selection during resource state preparation. As demonstrated in the previous section, different
logical observables do not benefit equally from HPS.
In many quantum algorithms, however, the logical
observable of interest is known in advance. We can
therefore exploit this information to preferentially
protect those parts of the computation that contribute
to the final measurement outcome. We refer to this
approach as \emph{observable-aware HPS}.

To implement observable-aware HPS, we propagate
the logical observable of interest backwards through
the circuit \cite{cain2025fast,bonilla2026neural, wang2026qvoi}.
This allows us to
identify, for each logical patch and temporal segment,
which checks contribute to the protection of the desired observable. We then redistribute the available preparation budget
accordingly, while keeping the total expected number
of qubit preparations unchanged.  For each patch and temporal segment, collectively
indexed by $s$, we assign a weight $1+a_s$, where
$a_s\in\{0,1,2\}$ denotes the number of relevant
syndrome check types (primal and dual). When several
logical observables are measured, we consider the
union of their relevant check types.

Let $q_s$ denote the number of qubit preparations without post-selection, $c_s$ the expected number under ordinary HPS, and $c_s^{(0)}$ the corresponding number when requiring zero syndrome events at all available stages of the hierarchy. We redistribute
the preparation budget according to
\begin{equation}\label{eq:allocation}
\begin{aligned}
 c'_s &= \min\bigl\{c_s^{(0)},\,
 q_s+\lambda(1+a_s)(c_s-q_s)\bigr\},\\
 \sum_s c'_s &= \sum_s c_s ,
\end{aligned}
\end{equation}
where $\lambda$ is a normalization factor ensuring
that the total expected number of qubit preparations remains unchanged. We emphasize that observable-aware HPS modifies
only the allocation of the preparation budget. Within each region, primal and dual syndrome events are still assigned equal weight, in contrast to
the observable-specific acceptance criteria investigated in Appendix~\ref{app:tailored}.

\subsection{Five-qubit random Clifford circuits}
To evaluate the performance of observable-aware HPS,
we adapt the random Clifford circuits of Ref.~\cite{bonilla2026neural} to five logical qubits
on the RHG lattice. We generate 40 random circuits
at each circuit depth $L=4, 8, 12, 16$, alternating
layers of two disjoint CNOT gates with layers of
single-qubit Clifford gates. Each circuit requires
$T = 4L + 5$ layers of the RHG lattice (Appendix~\ref{app:circuits}). We use the same 160
circuits for all code distances, physical error
rates and readout strategies.

We consider two readout strategies, corresponding
to the measurement of a single logical observable
and the full computational output. For the \emph{target readout}, we randomly select one input
stabilizer and evaluate the probability of incorrectly
decoding the sign of its propagated Pauli product.
For the \emph{joint readout}, we measure all five
logical qubits and evaluate all deterministic
parity constraints imposed by the ideal circuit
in the chosen measurement basis. A logical failure
occurs whenever at least one of these constraints
is violated after decoding. Importantly, under our stochastic Pauli noise model and syndrome-based decoding, the logical failure
probability for the joint readout is equal to the total variation distance (TVD) between the ideal
and decoded output distributions
(Appendix~\ref{app:tv}). This allows us to directly
quantify the effect of HPS on the accuracy of the
full output distribution. For both readout strategies, we average the logical error rates over the 40 random circuits at each
depth before calculating the relative LER reduction.

Fig.~\ref{fig:random} presents the relative LER
reduction as a function of circuit depth for both
readout strategies. Remarkably, both ordinary and
observable-aware HPS outperform the larger code in
all 72 configurations. The LER reduction ranges
from $33.6\%$ to $69.6\%$ for ordinary HPS and
from $49.8\%$ to $80.7\%$ for observable-aware HPS. Furthermore, observable-aware HPS outperforms
ordinary HPS in all 72 configurations, providing
an additional average LER reduction of $30.8\%$
for the target readout and $17.9\%$ for the joint
readout, at the same expected preparation cost.

The larger improvement observed for the target
readout can be understood from the allocation rule
in Eq.~(\ref{eq:allocation}). Protecting a single
logical observable allows us to concentrate the
available preparation budget on a smaller subset
of the computation. As the number of observables
increases, a larger fraction of the computation
requires protection, reducing the flexibility
in redistributing the preparation budget. This distinction is also reflected in the performance
of individual circuits. Of the 2,880 comparisons,
observable-aware HPS yields a lower estimated LER
in 2,825 cases, a higher LER in 45 cases and an
identical LER in the remaining ten. Of the 45 cases
in which ordinary HPS performs better, 43 correspond
to the joint readout.

\subsection{Magic-state injection and teleportation}

Finally, we investigate whether the advantage of HPS
extends to the implementation of non-Clifford gates.
In particular, we consider two building blocks of universal fault-tolerant quantum computation, namely the implementation of a logical $T$ gate through
magic-state injection and the teleportation of a
logical magic state.

In both experiments, we assume access to an ideal
magic state $\ket{A}=T\ket{+}$, thereby excluding
the cost and errors associated with its preparation.
For the injection experiment, we initialize the
logical input in $T^\dagger\ket{+}$, such that the
ideal output following the application of the $T$
gate is $\ket{+}$. For teleportation, we define the logical error rate as the infidelity of the corrected output
state with respect to $\ket{A}$. Both experiments involve two
logical patches and nine layers of the RHG lattice.

An additional consideration in applying
observable-aware HPS to these circuits is that the
required correction may depend on the outcome of
an intermediate measurement \cite{zhou2025low}.
Since this outcome is unknown during resource state
preparation, we allocate the preparation budget
according to the union of the observables associated
with all possible measurement outcomes
(Appendix~\ref{app:circuits}).

As shown in Fig.~\ref{fig:magic}, both ordinary and
observable-aware HPS outperform the larger code in
all 18 configurations, with LER reductions ranging
from $52.6\%$ to $66.3\%$ for injection and from
$44.7\%$ to $62.6\%$ for teleportation. Unlike the random Clifford circuits, however,
observable-aware HPS provides no consistent additional
advantage.  The small
number of logical patches and the need to protect
multiple possible measurement outcomes leave less
flexibility in redistributing the preparation budget.

Taken together, these results demonstrate that the
advantage of HPS extends beyond quantum memories and
individual logical gates to logical computations.
While the additional benefit of observable-aware
HPS depends on the circuit and the desired readout, ordinary HPS alone outperforms the larger code in all 2,898 individual comparisons. Both approaches
satisfy the preparation budget while reducing the
peak number of live qubits by $35.8\%$ to $69.2\%$.
Detailed results and resource requirements are
provided in the \suppref{26}{supplementary tables}.

\onecolumngrid
\bigskip
\noindent\begin{minipage}{\textwidth}
\makeatletter\def\@captype{figure}\makeatother
\centering
\includegraphics[width=\textwidth]{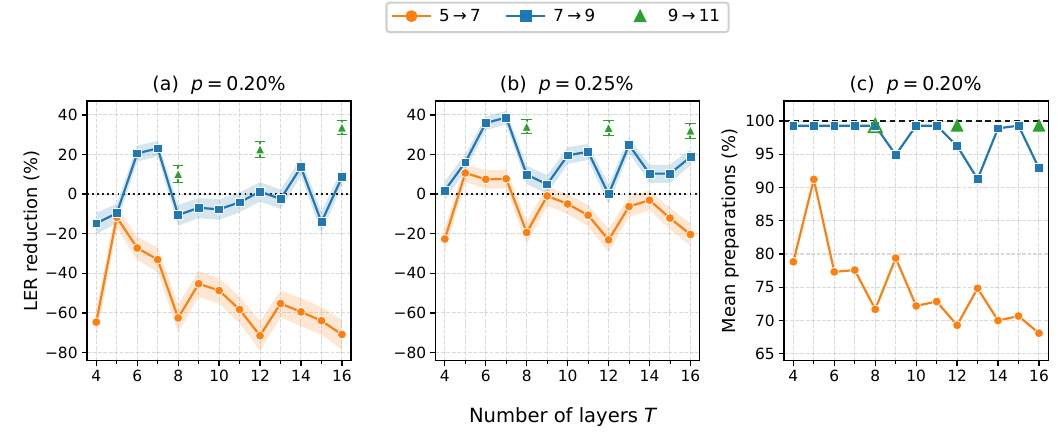}
\caption{\label{fig:lowernoise}Memory performance at lower noise. (a,b) Relative reduction in mean LER. Values above the dotted line favor post-selection. Shaded bands and error bars give pointwise 95\% intervals. At both rates we tested $5\to7$ and $7\to9$ at every duration and $9\to11$ only at $T=8,12,16$ (triangles). (c) Mean preparations including retries as a percentage of the unselected memory's cost at $p=0.2\%$. }
\end{minipage}\par
\medskip
\twocolumngrid

\section{Discussion}
\subsection{Performance at lower physical error rates}\label{sec:lowernoise}

As observed in the memory experiments, the advantage
of HPS generally increases with the physical error
rate. This naturally raises the question of whether
this advantage persists at lower physical error rates,
where increasing the code distance becomes increasingly
effective in suppressing logical errors.

Two factors may limit the performance of HPS in this
regime. First, as the physical error rate decreases,
syndrome events become less frequent, and HPS may
reach saturation before exhausting the available
preparation budget. Second, errors introduced during
the irreversible connections between independently
prepared regions and the computation cannot trigger
a retry. Consequently, the suppression of these errors
relies on the underlying error-correcting code, favoring
the larger code distance. Increasing the code distance $d$, however, may partially
compensate for these effects. Larger patches
allow more syndrome checks to be evaluated before
attachment, while logical error chains must extend
over a greater distance, potentially increasing the
likelihood of detecting them during post-selection.

To investigate this possibility, we extend our memory
experiments to physical error rates of $p=0.2\%$ and
$0.25\%$. For $d=5$ and $7$, we consider all memory
durations between $T = 4$ and $16$ layers. Due to the
computational cost associated with estimating low
logical error rates, we restrict our investigation
at $d = 9$ to $ T= 8, 12$ and $16$ layers.

Fig.~\ref{fig:lowernoise} presents the relative LER
reduction for these experiments. At $p=0.2\%$,
the standard $d = 7$ memory outperforms
the post-selected $d = 5$ memory for all
13 memory durations. Increasing the distance to
$d = 7$ yields mixed results, with four configurations
favoring HPS, six favoring the larger code and three
remaining statistically inconclusive. At $d=9$,
however, HPS outperforms the standard $d = 11$
memory for all three investigated durations, achieving
LER reductions of $10.2\%$, $22.7\%$ and $33.7\%$
for $T=8,12$ and $16$, respectively. Remarkably, across both physical error rates, the
estimated relative LER reduction increases with code
distance in all 32 comparisons at fixed $p$ and $T$.
Furthermore, both qubit constraints are satisfied
in all 58 configurations
(\suppref{6}{supplementary tables}).

The improvement with code distance cannot be
attributed solely to better utilization of the
preparation budget. For example, at $p=0.2\%$ and
$T=8$, both $d=7$ and $d=9$ utilize $\approx 99\%$ of
the available budget, yet the relative LER reduction
increases from $-10.6\%$ to $10.2\%$. This observation
is consistent with the increased likelihood of
a logical error chain intersecting checks accessible
to post-selection.

These results suggest that increasing the code
distance may extend the advantage of HPS to lower
physical error rates. Nevertheless, the preparation
budget available for retries grows only linearly
with $d$, whereas the number of physical qubits in
each layer grows quadratically. Whether the observed
trend persists at larger code distances therefore
remains an open question.

\subsection{Improving hierarchical post-selection}

Throughout this work, we employ a relatively simple
post-selection scheme, using the same acceptance criterion and construction procedure across all
code distances and physical error rates. While this allows us to demonstrate the generality of
our approach, the resulting hierarchy is by no
means optimal.

Our comparison with the frozen and partial gaps
suggests that the ability to reject and replace
smaller regions during assembly has a greater
impact on the logical error rate than the choice
of the acceptance criterion itself. Nevertheless,
the hierarchical construction is compatible with
more sophisticated confidence measures, including
learned approaches~\cite{dentelski2026soft,chen2026online},
which may further improve its performance.

Another direction for improvement concerns the
distribution of the preparation budget across
successive temporal segments. In particular, the
first segment can accommodate larger independently
prepared regions, since it does not require holding
qubits connecting it to a preceding segment.
However, allocating a larger fraction of the
preparation budget to the first segment may come
at the expense of protecting the remainder of
the computation. For example, for a memory of distance $d = 7$ and
duration $T = 16$ at $p = 0.3\%$, an alternative
assembly schedule distributing additional
post-selection tests across all four segments
increased the relative LER reduction from $21.5\%$
to $44.3\%$, at nearly identical preparation cost
and a slightly lower peak number of live qubits
(\suppref{5}{supplementary tables}).

The results obtained using observable-aware HPS
further demonstrate the potential of tailoring
the preparation budget to the computation.
Our current allocation rule depends only on the
number of relevant syndrome check types within each patch and temporal segment.
A more refined approach could account for the
relative contribution of individual physical
errors to the failure probability of the desired
logical observable.

Optimizing the assembly order, acceptance criteria
and distribution of the preparation budget jointly
may therefore allow further suppression of logical
errors without increasing the physical qubit
requirements.

\subsection{Limitations and outlook}

Throughout this work, we employ correlated MWPM for decoding both the standard and post-selected
implementations. Since post-selection modifies the distribution of errors encountered by the decoder,
the choice of decoding algorithm may affect the two
implementations differently. Whether the observed
advantages persist under more computationally intensive decoding algorithms remains an open question.

We also assume ideal qubit storage and reuse. Although MBQC inherently requires qubits to be
retained until their final entangling operations
and measurements, repeated preparation attempts may extend this waiting time. We account for the associated spatial requirements through the peak
number of live qubits, while leaving the effects of storage errors and preparation latency for
future work.

Due to computational limitations, we restrict our comparisons to code distances $d$ and $d + 2$.
However, our approach naturally extends to larger distance differences, allowing for more aggressive post-selection through an increased preparation
budget. An appealing implication of this approach is the
possibility of trading temporal overhead for spatial
resources. By allowing additional preparation attempts,
HPS may enable fault-tolerant computations on
substantially smaller quantum devices than would
otherwise be required to achieve the same logical
error rate. This trade-off is particularly relevant for photonic and neutral-atom architectures, where physical qubits can be continuously prepared, measured and replaced. Ultimately, the ability to trade preparation time
for spatial resources may bring fault-tolerant quantum computations within reach of substantially smaller and more readily available quantum devices.

\section{Conclusions}

In this work, we introduced a hierarchical post-selection scheme for fault-tolerant quantum
computation on the RHG lattice. By exploiting the inherent structure of MBQC, we showed how
post-selection can be incorporated throughout a quantum computation by progressively assembling,
measuring and selectively replacing independently
prepared resource states, without discarding the encoded quantum information.

Our comparison with gap-based post-selection
methods revealed that the ability to reject and replace smaller regions during assembly has a
substantially greater impact on the logical error
rate than the sophistication of the acceptance
criterion itself. This allows us to employ a simple
post-selection criterion based solely on the number
of syndrome events, requiring neither additional
decoding nor precomputed confidence measures.
Furthermore, we introduced observable-aware HPS,
demonstrating that knowledge of the desired logical
observable can be exploited to further suppress
logical errors without increasing the expected
number of qubit preparations.

We demonstrated the advantages of HPS across
quantum memories, a complete generating set of
logical Clifford gates, magic-state injection
and teleportation, and multi-qubit random Clifford
circuits. For physical error rates between $0.3\%$
and $0.5\%$, HPS achieved a lower mean LER than
the corresponding standard implementation of
distance $d+2$ in every configuration investigated.
At lower physical error rates, our results suggest
that increasing the code distance can extend the
regime in which HPS remains advantageous.

Taken together, our results show that the physical resources required to increase the
code distance can be utilized more effectively through hierarchical post-selection, achieving
lower logical error rates while simultaneously reducing the peak number of live qubits and
remaining within the same preparation budget.

\textit{Data and code availability}.- The Supplementary Material, simulation data and code are archived on Zenodo
(\href{https://doi.org/10.5281/zenodo.25443497}{10.5281/zenodo.25443497}).
The \href{https://github.com/DavidDentelski/RHG-HPS}{GitHub repository} includes instructions for reproducing all figures and tables.

\textit{Use of AI}.- The research was conceived and directed by the author. ChatGPT Astra 6.3 was used to identify the resource-state construction, develop and perform the numerical simulations,
and assist in polishing the manuscript. Anthropic Fable 5.2 suggested the scaling argument
presented in the Discussion. The author takes full responsibility for the content of this paper and all related materials.

\renewcommand{\bibfont}{\small\raggedright}
\bibliographystyle{unsrt}
\bibliography{references}
\onecolumngrid
\clearpage
\twocolumngrid
\appendix
\section{Syndrome checks and logical observables
on the RHG lattice}\label{app:rhg}

A cluster state associated with a graph $G=(V, E)$
is constructed by initializing each physical qubit
in $\ket{+}$ and applying CZ gates between neighboring
qubits~\cite{raussendorf2001one, hein2006entanglement},
\begin{equation}
    \ket{G}=\prod_{(i,j)\in E}\CZ_{ij}
    \ket{+}^{\otimes |V|}.
\end{equation}
The resulting state is stabilized by the operators
$K_i=X_i\prod_{j}Z_j$, where the product runs over all neighbors $j$ of vertex $i$. 

The RHG cluster state can be constructed by foliating
the two-dimensional surface code along a third, temporal dimension~\cite{raussendorf2007topological, bolt2016foliated}. In its bulk, each elementary
cell is associated with six physical qubits located
at the centers of its faces. In the product of the six corresponding stabilizers, each $Z$ operator appears
twice and cancels, leaving a six-qubit stabilizer
consisting solely of $X$ operators
\cite{raussendorf2007topological}. Consequently,
denoting the measurement outcome of qubit $i$ by
$m_i\in\{-1,+1\}$, we obtain
\begin{equation}
    \prod_{i\in\partial c}m_i=+1
\end{equation}
in the absence of errors, where $\partial c$
denotes the six faces of cell $c$. A product of
$-1$ indicates a syndrome event.

As illustrated in Fig.~\ref{fig:checks}, each
syndrome check extends over three consecutive
layers, involving one measurement from each of
the two outer layers and four measurements from
the intermediate layer. At the spatial boundaries,
the corresponding checks may involve fewer qubits.
A syndrome check becomes available for post-selection
only once all its constituent qubits have been
measured.

In addition to local syndrome checks, products of
measurement outcomes over extended correlation
surfaces allow us to track the evolution of logical
observables. Following the convention of
Ref.~\cite{arwas2026blueprint}, the primal and dual
correlation surfaces associated with $X_L$ and
$Z_L$ are obtained by extending vertical and
horizontal logical strings, respectively, along
the temporal direction.

To evaluate the preservation of these logical
observables, we embed the noisy memory between
ideal input and output layers. We choose the
number of additional layers such that the first
and last layers have the same parity and are
compatible with the logical observable being
measured. The corresponding temporal boundaries
are specified in the \suppref{2}{supplementary
tables}. Both logical observables are evaluated using the
same realization of physical errors within the
noisy region. However, since their temporal
boundaries differ, we construct a separate detector
error model for each observable.

\section{Assembly schedule and threshold calibration}
\label{app:policies}

Constructing the hierarchy requires us to determine
both which regions can be tested before attachment
and how strictly each region can be post-selected.
The former is constrained by the peak number of
simultaneously live qubits, while the latter is
constrained by the expected total number of qubit
preparations. In this appendix, we describe how
we determine the assembly schedule and acceptance
thresholds under these two constraints.

\subsection{Spatial assembly and peak qubit count}

\begin{figure*}[t]
\centering
\includegraphics[width=\textwidth]{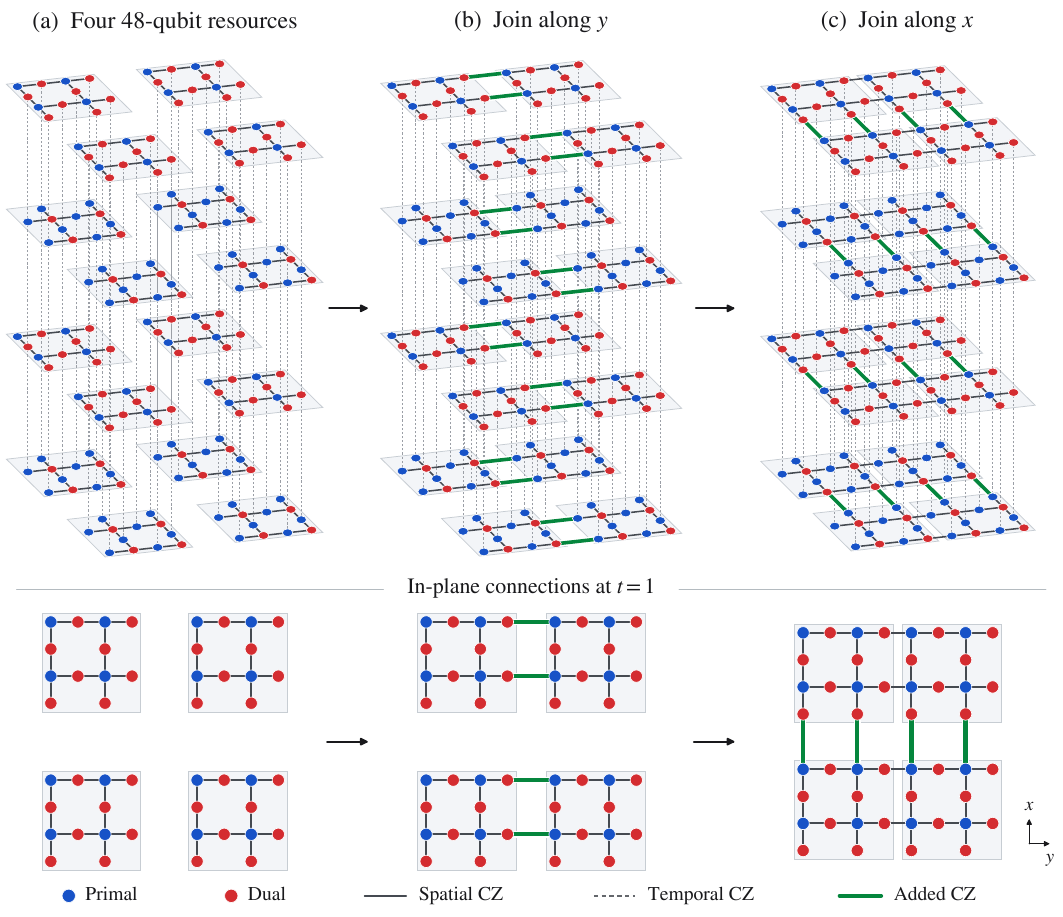}
\caption{\label{fig:assembly}Hierarchical assembly
of four 48-qubit resource states. The upper row
shows the three-dimensional cluster state, while
the lower row shows a single layer. (a) Four
independently prepared resource states. (b) Pairwise
connections along the $y$ direction. (c) Connection
of the two pairs along the $x$ direction. Green
edges denote the CZ gates added at each stage.
Previously measured qubits are shown for clarity.}
\end{figure*}

Extending post-selection to larger regions allows
us to evaluate additional syndrome checks before
attachment. However, constructing these regions
may require a larger number of simultaneously live
qubits, since some of the constituent qubits must
be retained until the corresponding connections
are completed. 

Fig.~\ref{fig:assembly} illustrates the first two
spatial joins between bulk resource states.
Starting with independently prepared resource
states, we first connect neighboring pairs along
the $y$ direction and subsequently connect these
pairs along the $x$ direction. We then complete
the remaining connections along $x$ and finally
along $y$. Resource states truncated by the spatial
boundaries are joined to their neighbors before
this procedure. When additional layers are required
according to Eq.~(\ref{eq:segments}), the corresponding
temporal joins precede the spatial assembly. For example, a four-layer segment of distance $d=9$
contains 25 independently prepared resource states,
providing 40 syndrome checks. Completing the spatial
boundaries and pairing the resulting regions along
$y$ increases this number to 82. Completing the
entire segment allows us to evaluate a total of
144 syndrome checks before attachment
(\suppref{2}{supplementary tables}).

The peak number of live qubits depends on the order
in which these regions are prepared. Within each
region, we recursively determine the preparation
order of its constituents that minimizes the peak
number of live qubits, accounting for qubits retained
from previously accepted constituents. We apply the
same procedure to the independently prepared regions
within each segment.

Successive segments are constructed in temporal
order. Once a segment is connected to the computation,
its input qubits are released as soon as their
remaining operations are completed, while the output
interface is retained for attachment to the next
segment. For a stand-alone four-layer resource,
both temporal interfaces remain open.

\subsection{Expected preparation cost and threshold
calibration}

Consider a region $i$ constructed by joining several
independently prepared and accepted regions.
A rejection requires us to repeat the preparation
of all its constituents, including their respective
post-selection procedures. The expected preparation
cost can therefore be calculated recursively.

Let $c_i$ denote the expected number of qubit
preparations required for a single attempt at
constructing region $i$, and let $P_i(h)$ denote
the probability of observing $h$ newly available
syndrome events, conditional on the acceptance
of all its constituents. The probability of
accepting region $i$ is then
\begin{equation}
    P_i^{\mathrm{acc}} =
    \sum_{h=0}^{k-1} P_i(h) + fP_i(k).
    \label{eq:acceptance}
\end{equation}
Since each preparation attempt is independent,
the expected total number of qubit preparations
required to obtain an accepted region is
\begin{equation}
    C_i=\frac{c_i}{P_i^{\mathrm{acc}}}.
    \label{eq:retry}
\end{equation}

For an elementary resource state, $c_i$ is simply
the number of physical qubits it contains. For a
region constructed from smaller regions,
$c_i=\sum_j C_j$, where the sum extends over its
constituents. The total expected preparation cost
is obtained by summing $C_i$ over the independently
prepared regions at the end of the hierarchy.

We calculate $P_i(h)$ directly from the circuit-level
noise model, accounting for correlations between
syndrome events and conditioning on the acceptance
of all previously tested regions. Specifically, we
use a Walsh--Hadamard transform to evaluate the joint
probability distribution of the newly available
syndrome checks, conditioned on all earlier checks
being satisfied. Summing the probabilities of
syndrome patterns containing the same number of
events yields $P_i(h)$. This calculation requires
neither logical error simulations nor decoding.

At each stage of the hierarchy, we initially require
zero syndrome events, corresponding to $k = 0$ and
$f = 1$. If the resulting expected preparation cost
exceeds our target of $\approx 99\%$ of $Q(d + 2,T)$, we
relax the acceptance criterion at the current
stage while retaining all previous thresholds. We choose the smallest integer $k$ for which the
preparation target can be satisfied at $f  = 1$.
Since the expected preparation cost decreases
monotonically with increasing $f$, we determine
the smallest admissible value of $f$ by bisection.
All regions introduced at the same step share
the resulting acceptance criterion.

\subsection{Extending a saturated hierarchy}

As discussed in the main text, HPS reaches saturation
when all available syndrome checks are required
to be satisfied, yet the expected preparation cost
remains below the available budget. In this case,
we attempt to extend post-selection to larger
regions, subject to the peak qubit constraint.

Initially, we consider post-selection up to and
including pairwise connections along $y$ in all
segments. If this exceeds the peak qubit constraint,
we omit these connections from the initial
post-selection hierarchy of the first segment. Upon reaching saturation, we consider additional
spatial joins in chronological order of the segments,
following the assembly sequence described above.
At each stage, we examine all nonempty combinations
of independent joins that provide additional syndrome
checks. Among the combinations satisfying the peak
qubit constraint, we select the one that maximizes
the number of newly available checks. In the event
of a tie, we prioritize the combination requiring
fewer simultaneously live qubits, followed by a
fixed ordering of the regions. We then calibrate the acceptance criterion for the
newly constructed regions using the procedure
described above. We repeat this process until the
target preparation cost is reached or no additional
spatial join satisfies the peak qubit constraint.

As an example, consider a memory of distance $d=5$
and duration $T=11$ at $p=0.3\%$. The first segment
consists of seven layers, and the corresponding
standard memory allows a maximum of 150 simultaneously
live qubits. Completing both pairwise connections
along $y$ in the first segment would require 158
live qubits. Considered individually, the first connection
provides eight additional syndrome checks at a peak of 146 live qubits, while the second provides ten at a peak of 140 live qubits. We therefore select the second connection, resulting
in a total of 101 syndrome checks, all of which
are required to be satisfied. The expected cost is 1,268 qubit preparations, compared with the available
budget of 1,397. Although a fraction of the preparation
budget remains unused, no further spatial join can
be performed without exceeding the peak qubit
constraint.

\section{Absolute memory error rates and preparation counts}\label{app:rates}
\begin{figure*}[t]
\includegraphics[width=\textwidth]{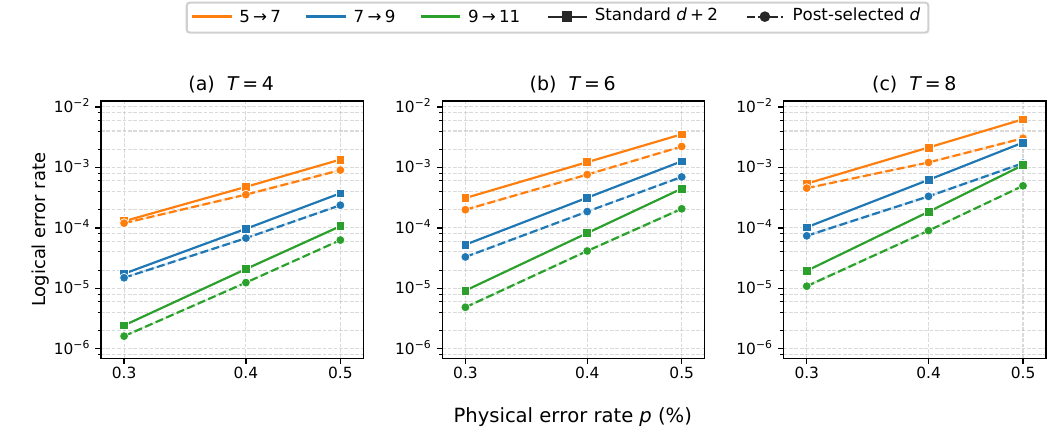}
\caption{\label{fig:comparison}Mean logical error probability per memory at (a) four, (b) six and (c) eight layers. Squares and solid lines show the unselected distance-$(d+2)$ memory. Circles and dashed lines show the post-selected distance-$d$ memory. Shading denotes pointwise 95\% confidence intervals.}
\end{figure*}

In the main text, we quantify the performance of HPS through the relative reduction in the LER and
the peak number of live qubits. Here, we present the corresponding absolute logical error rates and
examine the utilization of the available preparation
budget. Fig.~\ref{fig:comparison} presents the mean LER
as a function of the physical error rate for memory
durations of $T= 4, 6$ and $8$ layers. For all
three durations, the LER decreases with increasing code distance for both implementations, with HPS
consistently outperforming the corresponding standard memory of distance $d + 2$.

\begin{figure*}[t]
\includegraphics[width=\textwidth]{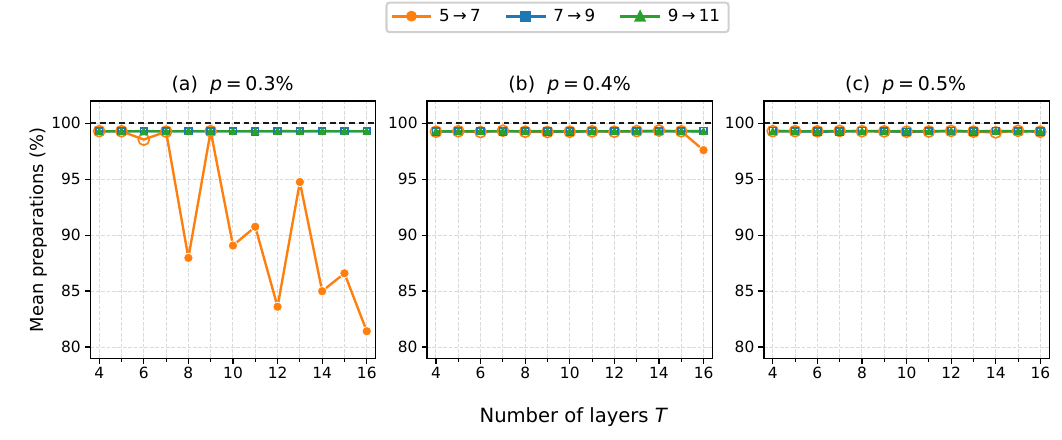}
\caption{\label{fig:preparations}Mean number of qubit preparations, including retries, as a percentage of the distance-$(d+2)$ count for each comparison in Fig.~\ref{fig:depths}. The dashed line marks the reference count. Most schedules reach the calibration target of $\approx 99\%$ in expectation. Nested markers indicate nearly coincident ratios.}
\end{figure*}

Fig.~\ref{fig:preparations} presents the mean number
of qubit preparations, including retries, as a percentage of the preparation budget. In most
configurations, HPS utilizes  $\approx 99\%$ of the available budget. The largest deviations
from this target occur for $d = 5$ at $p=0.3\%$, where the relatively low physical error rate and
the limited number of available syndrome checks lead to saturation. For example, at $T = 16$, HPS utilizes only $81.4\%$
of the available preparation budget, yet achieves
a $16.7\%$ reduction in the LER compared with the standard memory. This example illustrates
that HPS can simultaneously reduce the logical error rate, the total expected number of qubit
preparations and the peak number of live qubits. The complete numerical results for all memory
configurations are provided in the
\suppref{2}{supplementary tables}.

\begin{figure*}[!t]
\centering
\includegraphics[width=0.98\textwidth]{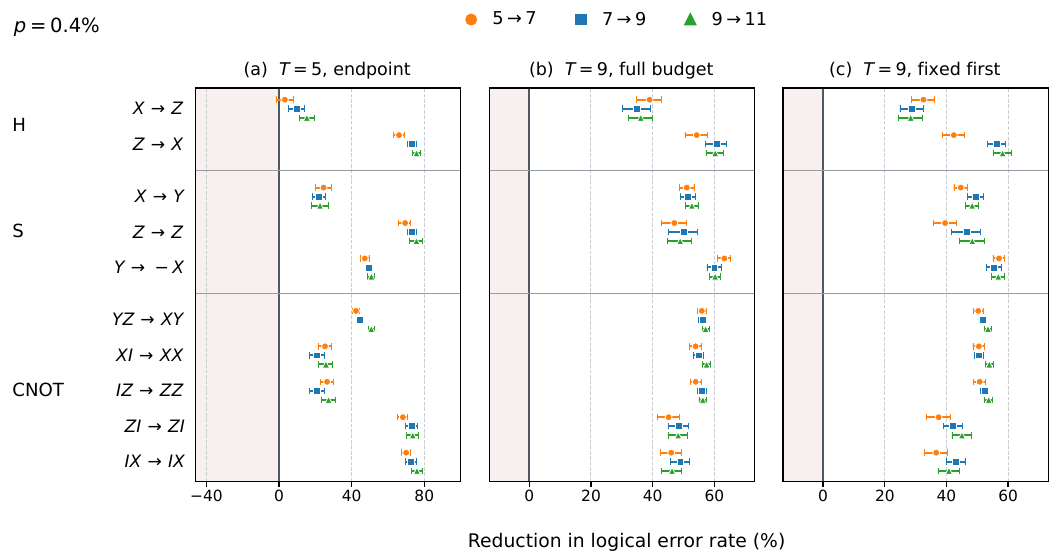}
\caption{\label{fig:gate-products4}Individual Pauli correlations at $p=0.4\%$, with the conventions and scales of Fig.~\ref{fig:gate-products}. The $5\to7$ Hadamard $X\to Z$ interval in (a) includes zero. The other 89 pointwise 95\% intervals favor post-selection.}
\end{figure*}

\begin{figure*}[!t]
\centering
\includegraphics[width=0.98\textwidth]{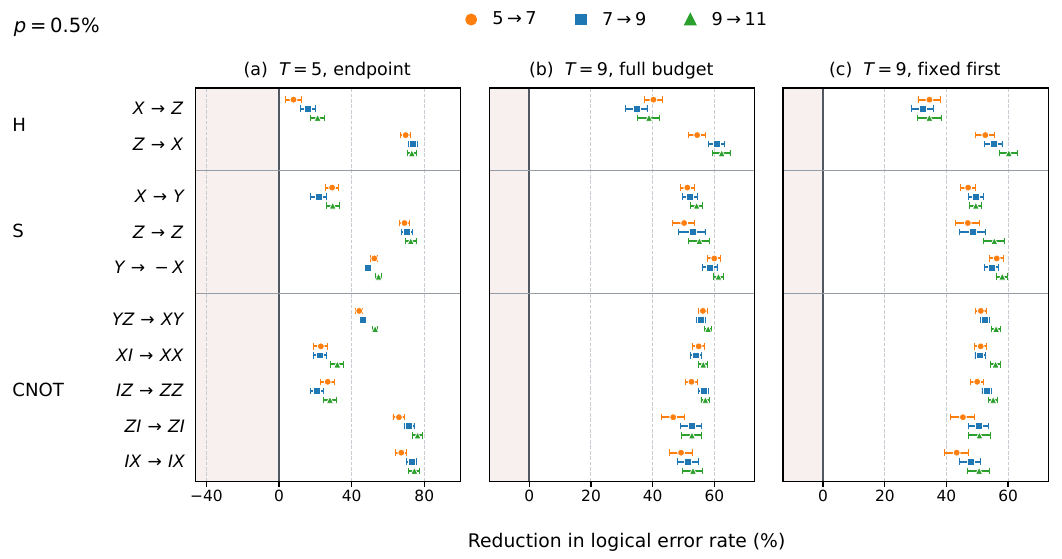}
\caption{\label{fig:gate-products5}Individual Pauli correlations at $p=0.5\%$, with the conventions and scales of Fig.~\ref{fig:gate-products}. All 90 pointwise 95\% intervals lie above zero, including those for the fixed first segment.}
\end{figure*}

\begin{figure*}[!t]
\centering
\includegraphics[width=\textwidth]{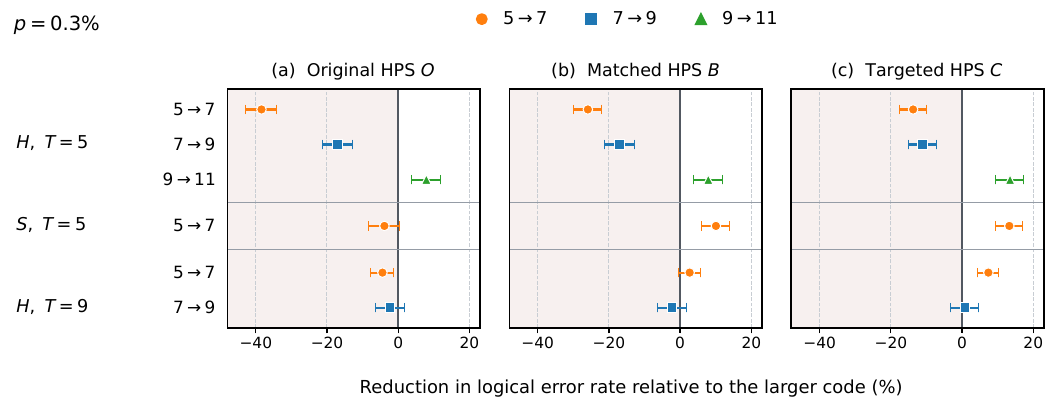}
\caption{\label{fig:tailored}Effect of prioritizing primal syndrome checks in six Clifford configurations at $p=0.3\%$. Each panel compares a different policy with the same fresh unselected reference $A$. The measured products are $X\to Z$ for $H$ and $X\to Y$ for $S$. The first segment is fixed at $T=9$. Only the $5\to7$ rows change assembly between (a) and (b). Panels (b) and (c) match expected preparation costs. Bars give pointwise 95\% intervals.}
\end{figure*}
\section{Dependence of HPS on the logical observable}
\label{app:tailored}
\label{app:gate-method}
\label{app:hbound}

In Sec.~\ref{sec:gates}, we observed that HPS can reduce
the mean LER of a logical gate while increasing the LER
for an individual observable. Here, we investigate the
origin of this asymmetry and whether we can improve the
protection of a known observable by changing which
syndrome events trigger a retry.

For each gate, we evaluate all observables using the
same physical faults and HPS decisions. We apply the
gate on the fifth layer. At each temporal boundary,
we add two ideal layers for $X$ or $Y$ and one for
$Z$, in the local frame of each patch. Only the
decoder has access to these additional layers.

\subsection{Asymmetry between logical observables}

Figs.~\ref{fig:gate-products}, \ref{fig:gate-products4}
and~\ref{fig:gate-products5} present the relative LER
reduction for each of the ten logical observables at
$p=0.3\%$, $0.4\%$ and $0.5\%$, respectively. All six
comparisons in which HPS does not yield a statistically
significant improvement involve the input observable
$X$. Five correspond to $X\to Z$ under $H$ and one
to $X\to Y$ under $S$.

To understand this asymmetry, consider the first five
layers of the Hadamard experiment, numbered from $0$
to $4$. Since both temporal boundaries remain open
during preparation, only checks centered on the three
inner layers can be completed before attachment. The
primal checks associated with $X$ can be centered only
on layer $2$, whereas the dual checks associated with
$Z$ can be centered on either layer $1$ or layer $3$. At $p = 0.3\%$, for example, we can evaluate 15 primal
and 32 dual checks at $d=5$, 30 and 60 at $d = 7$, and
40 and 84 at $d = 9$, respectively. Thus, even when
we assign equal weight to every syndrome event, the
number of opportunities to detect an error can differ
between the two logical observables. This imbalance
may contribute to the weaker protection of $X$.

\subsection{Prioritizing checks for a known observable}

We investigate whether prioritizing primal syndrome
checks can improve the protection of the logical $X$
observable. We consider six configurations at
$p = 0.3\%$ for which the advantage of ordinary HPS
over the larger code is either limited or absent
(Fig.~\ref{fig:tailored}).

To separate the effect of the assembly schedule
from that of the acceptance criterion, we compare
three HPS policies with the standard implementation
at distance $d + 2$ ($A$). Starting from the original
policy ($O$), we first modify the assembly at $d = 5$.
Delaying the preparation of the last tile allows one
additional spatial join before attachment, increasing
the number of available checks from 47 to 60.
We denote ordinary HPS on this assembly by $B$.
At $d = 7$ and $9$, we retain the original assembly,
so that $B = O$.

We then modify the acceptance criterion to prioritize
primal checks ($C$). At $d=5$, both $B$ and $C$
require zero events on the original 47 checks. Of
the 13 additional checks, $B$ counts all 13, whereas
$C$ counts only the five primal checks. The eight
dual checks remain available for decoding. At $d=7$
and $9$, we retain all tests that already require
zero events. At each remaining test, $C$ requires
zero newly detected primal events and applies the
acceptance threshold to the dual events.

We calibrate the thresholds so that $B$ and $C$ have
the same conditional acceptance probability at each
stage and hence the same expected preparation cost.
For $T=9$, we keep the first segment fixed for each
policy and use the same second segment throughout.

For $H$ at $5\to7$ and $T=5$, the additional join
increases the mean number of preparations from 543
to 631. Together, the changes in assembly and
acceptance criterion reduce the LER by $17.8\%$
relative to $O$. Comparing $C$ directly with $B$
at the same expected cost isolates a $9.7\%$
reduction due to the acceptance criterion alone. Across all six configurations, prioritizing primal
checks reduces the LER by $3.0$--$9.7\%$ relative
to $B$. All six reductions are significant at the
pointwise $95\%$ confidence level. Compared with
the larger code, three configurations favor $C$,
two favor the larger code and one is inconclusive.
Both qubit constraints are satisfied throughout
(\suppref{24}{supplementary tables}).

These results show that the choice of checks can
improve the protection of a specified observable
at fixed expected preparation cost. Since we did
not evaluate the effect of this choice on the other
observables of each gate, we retain the original
HPS policy for all gate averages in Sec.~\ref{sec:gates}.

\onecolumngrid
\clearpage
\twocolumngrid
\section{Observable-aware HPS and quantum circuits}\label{app:circuits}

Here we describe how we allocate retries when the
desired readout is known and how we evaluate logical
failures in the circuits of Sec.~\ref{sec:algorithms}.

\subsection{Observable-aware HPS}

We propagate each measured Pauli product backwards
through the circuit. In the local frame of a patch,
checks centered on even and odd layers protect the
$X$ and $Z$ components, respectively. We count each
relevant check type only once per patch and segment,
even if several observables require it.

We determine $\lambda$ in Eq.~(\ref{eq:allocation})
by bisection. For each patch and segment, we require
zero syndrome events at successive stages of assembly
until the next stage would exceed $c'_s$. At that stage
we adjust the acceptance threshold and probability
to meet the allocated budget.

For the same joint readout, we compare protecting
all deterministic parities with protecting only the
target observable. Protecting all parities lowers the
mean LER in 35 of 36 configurations at the pointwise
$95\%$ confidence level. The remaining comparison is
inconclusive (\suppref{32}{supplementary tables}).

\subsection{Random Clifford circuits}

We independently prepare each logical qubit in
$\ket{0}$ or $\ket{+}$ with equal probability.
For each CNOT layer, we randomly permute the five
qubits, pair the first four and choose the control
of each pair at random. The fifth qubit remains idle.

Each pair requires opposite patch orientations.
We randomly assign these orientations within each
pair and independently choose the orientation of
the idle patch. Between successive CNOT layers,
we apply $H$ when the orientation changes and $S$
otherwise. We choose the final orientations independently.

We select one input qubit uniformly at random and
propagate its stabilizer to obtain the target observable.
We measure each qubit in the basis specified by the
target and measure $X$ wherever the target acts as the
identity. For the joint readout, we retain a maximal
independent set of compatible stabilizer parities,
including the target.

\subsection{Joint failure and total variation distance}\label{app:tv}

For a given circuit, the ideal output is uniform over
the strings satisfying all deterministic parities~\cite{dehaene2003clifford}.
Let $S$ denote this set. A fixed pattern of Pauli faults
flips a fixed subset of the measured bits. Since both
HPS and decoding use only syndrome information and
independent randomness, the residual bit flips remain
independent of the ideal output string after selection.

A residual flip pattern either preserves every parity
and permutes the strings in $S$, or violates at least
one parity and maps every string outside $S$. Thus, if
the joint failure probability is $\epsilon$, the decoded
distribution $P$ remains uniform within $S$, with total
probability $1-\epsilon$. The remaining probability
$\epsilon$ lies outside $S$. Hence, for each circuit,
\begin{equation}\label{eq:tv}
 d_{\rm TV}(P,P_{\rm ideal})
 =\tfrac12\sum_y |P(y)-P_{\rm ideal}(y)|
 =\epsilon .
\end{equation}

\section{Gap-based post-selection on open boundaries}\label{app:gaps}

Before a region is attached to its neighbors, some
syndrome checks at its boundaries remain incomplete.
Here we describe how we use the available measurement
outcomes to estimate the reliability of the region
and compare gap-based post-selection with syndrome
counting at the same expected preparation cost.

\subsection{Frozen and partial gaps}

For each logical observable, $X$ or $Z$, we compare
the minimum matching weights $W_0$ and $W_1$ for the
two possible logical parities. A small gap
$|W_0-W_1|$ indicates that errors with either parity
can explain the observed syndrome almost equally well.
To account for incomplete checks, we first allow
syndrome events to be matched to the open boundaries.
We denote the minimum weight of this matching by $W$.

For the frozen gap~\cite{birchall2026macromux}, we
remove the events matched to the open boundaries and
calculate $W_0$ and $W_1$ for the remaining syndrome.
We then subtract the total weight $D$ of the removed
paths from the gap,
\begin{equation}
 g_{\rm f}=\max\{0,|W_0-W_1|-D\}.
\end{equation}
This corresponds to setting the penalty coefficient
$\phi = 1$ in \cite{birchall2026macromux}.
The partial gap~\cite{staples2026scalable} accounts
for possible outcomes of the incomplete checks.
We use a bounded search based on their minimum-weight
approximation. Let $\mathcal C$ denote the set of
syndrome completions visited in the search. For each
completion $c$, we calculate both matching weights
and use
\begin{equation}
 \widehat g_{\rm p}=
 \max\!\left\{0,\min_{c\in\mathcal C}
 \max_{b\in\{0,1\}} W_b(c)-W\right\}.
\end{equation}
Restricting the search gives an upper bound on the
value of this expression over all completions.
For either method, we favor regions with smaller
$e^{-g_X}+e^{-g_Z}$. Only measurements available
before attachment enter this decision.

\subsection{Matching the preparation budget}

To isolate the effect of the acceptance criterion,
we keep the assembly schedule and all tests requiring
zero events unchanged. At each remaining test, we
choose the gap threshold and the acceptance probability
at the threshold to match the conditional acceptance
probability of syndrome counting. By Eq.~(\ref{eq:retry}),
this preserves the expected preparation cost of each
region. The peak number of live qubits is unchanged.

For a single test per segment, let $B_j$ be the number
of qubits in segment $j$ and $Q_j$ its expected number
of preparations under HPS with syndrome counting.
Accepting the segment with probability $B_j/Q_j$
gives the same expected cost, including retries.
We achieve this probability by ranking the segment's
score against scores from independent samples of the
same noise model. We include only configurations in
which the incoming interface and the segment under
construction fit within the peak qubit budget.

\subsection{Computational cost}\label{app:gap-time}

For small regions, we precompute the gap scores
and use a lookup table during assembly. For whole
segments, we calculate the scores at each attempt.
Syndrome counting requires no matching calculations
for post-selection. We measure CPU time per accepted
memory, including retries, and report the cost of
building the tables separately. The timings exclude
physical preparation, syndrome extraction, final
decoding and hardware latency. The
\suppref{13}{Supplementary Material}
gives the implementation details and
\suppref{14}{timing results}.

\onecolumngrid

\end{document}